\documentclass[aps]{revtex4}
\usepackage{graphicx}
\usepackage{color}
\usepackage{xcolor}
\usepackage{mathrsfs}
\usepackage{amsmath}
\usepackage{yfonts}
\usepackage[skins,breakable]{tcolorbox}
\usepackage{tikz}
\usetikzlibrary{quantikz2}
\tcbuselibrary{listings}
\tcbuselibrary{breakable}
\newtcolorbox[auto counter, number within=chapter, number freestyle={\noexpand\thechapter.\noexpand\arabic{\tcbcounter}}] {circuit}{enhanced,fonttitle=\sffamily\bfseries\large,valign=center,drop fuzzy shadow,sidebyside,lefthand ratio=0.5,lower separated=false,enhanced,breakable,fonttitle=\bfseries,title=Quantum Circuit~\thetcbcounter}

\begin{document}

\title{Pascal's Triangle and Quantum Entanglement
\vspace{-2mm}}

\author{Asma Al-Qasimi}\thanks{corresponding author: alqasimi@liverpool.ac.uk}
\affiliation{Department of Electrical Engineering and Electronics, University of Liverpool, Liverpool, L69 3BX, United Kingdom}

\vspace{-2mm}
\begin{abstract} \noindent
In an experiment involving multiple independent trials of a simple two-outcome random process, such as tossing a coin, it is well-known that the cumulative result is described by the binomial probability distribution. In a quantum mechanical version, in which the coins are replaced by identical independent qubits, the same distribution will describe the cumulative outcomes, and it is intuitive that quantum entanglement is not present, otherwise the outcomes of measurements on different qubits will be correlated, and the trials will no longer be independent.  Here, we examine whether such assumptions are valid, and find that maximally entangled qubit states, symmetric under interchange of any pair of qubits (specifically, they are eigenvectors of the SWAP operator with eigenvalue $+1$), can also give a binomially distributed outcome.

\end{abstract}

\maketitle

Finding what defines ``classical'' and what defines ``quantum'' remains a tantalizing quest with few answers that are wholly satisfactory. For a long time, quantum entanglement was regarded as ``\emph{the} characteristic trait of quantum mechanics'' \cite{Schrodinger1935}, a view supported by applications in quantum computation. For example, Shor's algorithm \cite{Shor}, still the most impactful of all quantum algorithms, depends on entanglement \cite{ADBook}. Other quantities have been proposed as the \emph{true} signature of quantumness \cite{OllivierZurek,AsmaDiscord,Asma2022,AsmaDanielCont}, and entanglement has even been studied in classical systems \cite{Spree,QEb,Ebscripta,Zela,AsmaClass,Zela2}, but the question still holds: Which of these can potentially do something as impactful or as real on the practical level as Shor's algorithm can? In other words, it is not time to give up on entanglement, but to try to understand it from a different angle.

In this letter, we consider quantum situations that are analogous to classical ones and analyze the probability distribution of outcomes, where we investigate entangled quantum systems. We take the approach of studying classical coins and qubits (which can be thought of as quantum coins \cite{ADBook}), and compare the distribution of possible outcomes. Intuitively, one would expect that if the distribution of outcomes in the quantum case are like the classical counterpart, then quantum entanglement could not possibly exist in the system. This is because for a chain of entangled qubits, we know that the outcome of measurements of the individual qubits will strongly depend on each other, creating a complicated chain of conditional probabilities to describe them. This situation seems radically different from a series of independent trials of classical coins: We expect that they must have different distributions of outcomes. We will soon see that that is not the case.

To start, let us take the example of a classical coin, with equal probabilities of obtaining heads and tails. We want to consider the probability distribution of the outcomes if the coin is tossed $n$ times. These repeated identical and independent experiments are called Bernoulli trials. They have two possible outcomes: heads and tails. In this analysis, obtaining tails is considered a success, has probability $p$ associated with it, and is given a \emph{score} 1; obtaining heads is considered a failure, has probability $1-p$ associated with it, and is given score $=0$. After $n$ trials, the net score $m$ ($0 \le m \le n$) is a random variable whose probability is given by the \emph{binomial distribution}:
\begin{equation}
    P(m) = \binom nm p^m (1-p)^{n-m},
    \label{BDis}
\end{equation}

\noindent where $\binom nm = n!/m!(n-m)!$. 

For two ($n=2$) coins, eq.(\ref{BDis}) gives the following probabilities:
\begin{eqnarray}
P(0)&=&(1-p)^2 \nonumber \\
P(1)&=&2p(1-p) \nonumber \\
P(2)&=&p^2.
\label{scr2Coins}
\end{eqnarray}
If we evaluate eq.(\ref{BDis}) for $n$ from $0$ (no trials) to $3$, then the possible probability distributions are organized in this table:
\begin{center}
\begin{tabular}{ |c|c|c|c|c|c|} 
 \hline
 $m$ & $\binom nm p^m (1-p)^{n-m}$ & $n=0$ & $n=1$ & $n=2$ & $n=3$\\  [0.5ex]
 \hline
  $0$ &  $\binom n0 (1-p)^n $& $\binom 00$ & $\binom 10 (1-p)$ & $\binom 20 (1-p)^2$ & $\binom 30 (1-p)^3$ \\ [0.5ex]
 \hline
 $1$ & $\binom n1 p (1-p)^{n-1}$ & - & $\binom 11 p$ & $\binom 21 p(1-p)$ & $\binom 31 p(1-p)^2$ \\ [0.5ex]
 \hline
 $2$ & $\binom n2 p^2 (1-p)^{n-2}$ & - & - & $\binom 22 p^2$ & $\binom 32 p^2(1-p)$ \\ [0.5ex]
 \hline
 $3$ & $\binom n3 p^3 (1-p)^{n-3}$ & - & - & - & $\binom 33 p^3$ \\ [0.5ex]
 \hline
 \end{tabular}
 \end{center}

\begin{figure}[ht]
\centerline{\includegraphics[width=6cm]{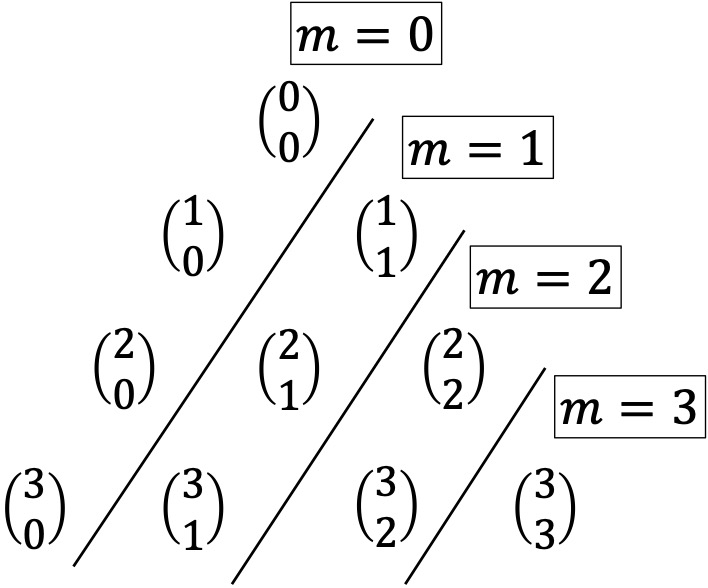}}
\caption{{\bf Pascal's triangle}. This is a display of the first 4 rows of Pascal's triangle. Each row corresponds to a given $n$, starting from $n=0$, at the very top of the triangle, going down to $n=3$. The elements viewed diagonally correspond to a particular $m$ in the binomial distribution, where $m$ cannot be larger than $n$. Each element of the triangle is of the form $\binom nm$.}
\label{fig:fig1}
\end{figure}

 Notice that the coefficients of these distributions represent the first 4 rows of Pascal's triangle; i.e., for $ 0 \le n \le 3$ (See Fig.~\ref{fig:fig1}).
 
If we consider the third row of Pascal's triangle; i.e., for $n=2$, then we have the coefficients $\binom 20 = 1$, $\binom 21 = 2$, and $\binom 22 = 1$. If we divide the row by $2^n=2^2$, the three numbers become: $\frac{1}{4}$, $\frac{1}{2}$, and $\frac{1}{4}$. These are the probabilities of obtaining 0 tails, 1 tail, and 2 tails, respectively, when a classical coin is tossed twice (or two classical coins are tossed once). This, of course, is assuming that the classical coins are fair; i.e. $p=1-p=\frac{1}{2}$.

What happens to the distribution of outcomes, if instead of two classical coins, we have two quantum coins; i.e., two qubits? We restrict ourselves to two-qubit quantum states that are eigenstates of the SWAP operator with eigenvalue 1, ensuring that the order in which qubits are measured has no effect \cite{SWAPnote}.  Let us consider the case of two separable and identical qubits in an equal superposition of $\ket{0}$ and $\ket{1}$ (We can think of  $\ket{0}$ as the state corresponding to the \emph{heads} outcome and $\ket{1}$ to the \emph{tails} outcome).  The state of the two-qubit system is given by:
\begin{eqnarray}
\ket{\psi} &=& \frac{1}{\sqrt{2}}\left(\ket{0} + \ket{1}\right)\otimes \frac{1}{\sqrt{2}}\left(\ket{0} + \ket{1}\right)\nonumber\\
&=& \frac{1}{2} \left( \ket{00} + \ket{01} +\ket{10} +\ket{11} \right).
\label{sep2Q}
\end{eqnarray}

\noindent Taking the absolute value squared of the coefficients, we obtain $\frac{1}{4}$, $\frac{1}{2}$, and $\frac{1}{4}$, respectively, for the probabilities of obtaining two ``$0$"s, one ``$0$" (and one ``$1$"), and two ``$1$"s. This is the binomial distribution, just like in the classical case. 

Not only is the classical binomial distribution reproduced when in the balanced situation, but also with situations in which the probabilities of obtaining heads and tails are not equal. The quantum analogue of that will be that each qubit will be represented by $\alpha\ket{0}+\beta\ket{1}$, where $|\alpha|^2+|\beta|^2=1$. In this case, the two-qubit state is given by:
\begin{equation}
\ket{\psi} = \alpha^2\ket{00} + \alpha\beta\ket{01} +\beta\alpha\ket{10} +\beta^2\ket{11}.
\label{sep2QGen}
\end{equation}
\noindent Here, the probability of obtaining two ``$0$"s, one ``$0$" (and one ``$1$"), and two ``$1$"s, are $|\alpha|^4$, $2\alpha\beta$, and $|\beta|^4$, respectively. One obtains exact correspondence to these probabilities (in terms of heads and tails) in the case of two classical coins with unequal probabilities for obtaining heads and tails in each coin. Therefore, whether the coins are balanced or not, for the two identical and separable qubits case, the distribution of outcomes is equivalent to the binomial distribution in the classical identical two coins case.

What about the distribution of outcomes for $n$ identical separable qubits? If we consider the case where all the qubits are in an equal superposition of $\ket{0}$ and $\ket{1}$ and use the \emph{binomial theorem}, grouping the probabilities of the kets that have an equal number of ``$0$"s and`` $1$"s, then what we find is that the probabilities are given by the row in Pascal's triangle corresponding to $n$ divided by $2^{n}$ (the sum of the elements of the row). Here, the probability of obtaining the state with $(n-m)$ ``$0$"s and $m$ ``$1$"s is given by: $\frac{1}{2^{n}} \binom nm$, which is also the binomial distribution for the outcomes of tossing $n$ identical classical coins. If we take the unbalanced case, and, again, use the binomial theorem, we obtain $\binom nm |\alpha|^{2(n-m)} |\beta|^{2m}$ as the probability of measuring $(n-m)$ ``$0$"s and $m$ ``$1$"s. Again, this distribution matches that of the unbalanced $n$ classical coins case. Therefore, whether the qubit states are balanced or not, in the separable $n$-qubit case, we also find that the distribution is binomial, just like the analogous classical case. 

It is tempting at this stage to conclude that if the distribution of outcomes is binomial, then we have separable states, but is that true? What is the distribution when we have an entangled state? Entanglement presupposes strongly correlated outcomes. How could an entangled system possibly give a binomial distribution for its score? Intuitively, one would expect the distribution in this case to deviate from the binomial distribution. First, we will consider the two-qubit case, where, as mentioned above, we assume symmetry between the qubits (the total state is an eigenstate of the SWAP operator). Thus, the state is given by the following:

\begin{equation}
\ket{\psi_2} = (1-p) \ket{00} + \sqrt{p(1-p)}e^{i\phi_1} \left( \ket{01}+\ket{10} \right) + p e^{i\phi_2}\ket{11},
\label{2Qent}
\end{equation}

\noindent where $\phi_1$ and $\phi_2$ are phases.

If we calculate the probabilities of obtaining no ``$1$"s, one ``$1$", and two ``$1$"s for the state in eq.(\ref{2Qent}); i.e., we calculate $P(0)$, $P(1)$, and $P(2)$, we find that they are exactly what we got in the classical case in eq.(\ref{scr2Coins}). Next, we find out how entangled $\ket{\psi_2}$ is by calculating its concurrence \cite{Wootters} to obtain:

\begin{equation}
C(\ket{\psi_2}) = 4(1-p)p\left|\sin{\left(\phi_1 - \frac{\phi_2}{2}\right)}\right|.
\label{psi2C}
\end{equation}

\noindent For the values $\phi_1=0$, $\phi_2=\pi$, and $p=1/2$, the state is $\ket{\psi_2} =1/2(\ket{00}+\ket{01}+\ket{10}-\ket{11})$, and the concurrence is $C(\ket{\psi_2}) =1$, which corresponds to being maximally entangled. This means that we have a state that is maximally entangled but whose score is given by the binomial distribution, just like in the classical coin case!  This state can be created using two Hadamard gates and a CZ gate as shown in the following quantum circuit:
\begin{center}
\begin{quantikz}
\lstick{$\ket{0}$}
&\gate{\hat{H}}
&\ctrl{1}
&\qw\\
\lstick{$\ket{0}$}
&\gate{\hat{H}}
&\gate{\hat{Z}}
&\qw\\
\end{quantikz}
\end{center}

This quantum circuit is within the capabilities of several quantum computing platforms, such as ion traps, superconductors, and photonics (for an introduction to these technologies, see Chapter 7 of \cite{ADBook}). The resultant probability distribution can be estimated by multiple preparations of the quantum state which starts by implementing the circuit, followed by measurement in the computational basis and recording of the frequency of different outcomes.

Let us extend the same ideas to the three-qubit case.  Consider the following three-qubit state which is invariant under a SWAP applied to any pair of qubits:
\begin{equation}
\ket{\psi_3} = (1-p)^{3/2}\ket{000} +\sqrt{p}(1-p)e^{i\phi_1} (\ket{001}+\ket{010}+\ket{100})+p\sqrt{1-p}e^{i\phi_2}(\ket{011}+\ket{101}+\ket{110})+p^{3/2}e^{i\phi_3}\ket{111},
\label{3Qent}
\end{equation}
\noindent where all the $\phi_i$s are phases. 
The probabilities of the possible scores in this case are given by:
\begin{eqnarray}
P(0)&=&(1-p)^3 \nonumber \\
P(1)&=&3p(1-p)^2 \nonumber \\
P(2)&=&3p^2(1-p) \nonumber \\
P(3)&=&p^3.\label{scr3Coins}
\end{eqnarray}

\noindent This is the same binomial distribution as in the three classical coin case. Notice how the coefficients in these probabilities correspond to the elements of the fourth row of Pascal's triangle. 

How can the entanglement of the state in eq.(\ref{3Qent}) be characterized? In general, there are various ways to characterize tripartite entanglement \cite{cunha}; in our case, since we are dealing with symmetric states; i.e., eigenstates of the SWAP operator with eigenvalue $1$, we adopt the following approach. We will split the three ($n=3$) qubits into two subsystems, one consisting of two ($n-1$) qubits and the other of one qubit. Which qubit is singled out is irrelevant because of the symmetry in the system. This division into two allows us to use bipartite concurrence as a measure of the state entanglement. The state $\ket{\psi_3}$ is first written in this form:
\begin{equation}
\ket{\psi} = \ket{\chi_0} \otimes \ket{0}+\ket{\chi_1} \otimes \ket{1},
\label{psiBrk}
\end{equation}
\noindent where $\ket{\chi_0}$ and $\ket{\chi_1}$ are un-normalized 2-qubit states. If we trace out this two-qubit subspace, we obtain a reduced density matrix for the single qubit; calculating its determinant gives us the following formula for concurrence:
\begin{equation}
C(\ket{\psi})=2 \sqrt{\braket{\chi_0}{\chi_0}\braket{\chi_1}{\chi_1}-|\braket{\chi_0}{\chi_1}|^2}.
\label{Cgen}
\end{equation}
\noindent 
Now, let us apply eq.(\ref{Cgen}) to states of the form shown in eq.(\ref{3Qent}). Here, one can show, after some algebra, that
\begin{equation}
C(\ket{\psi_3})= 4 p (1-p)\sqrt{2 (1-p)^2\sin^2\left(\phi_1-\frac{\phi_2}{2}\right)+(1-p)p\sin^2\left(\frac{\phi_1}{2}+\frac{\phi_2}{2}-\frac{\phi_3}{2}\right)
+2 p^2\sin^2\left(\frac{\phi_1}{2}-\phi_2+\frac{\phi_3}{2}\right)
}.
\label{Cgen3}
\end{equation}
If all three phases $\phi_1$, $\phi_2$ and $\phi_3$ are $0$, we recover the separable state and $C=0$, as expected. One can also show that the maximum value of $C(\ket{\psi_3})$ will be $2\sqrt{p(1-p)}$; the values of the phases at which this maximum occurs have involved expressions which are not very informative, so we do not include them here, but for the special case $p=1/2$, the expressions are simplified, and, for the phases $\phi_1=0$, $\phi_2=\phi_3= \pi$, we find $C=1$. Thus the following state is an example of a maximally entangled state which reproduces the binomial distribution for 3 qubits:  
\begin{equation}
\ket{\psi_3} = \frac{1}{2\sqrt{2}}(\ket{000} +\ket{001}+\ket{010}+\ket{100}-\ket{011}-\ket{101}-\ket{110}-\ket{111}),
\label{3Qent2}
\end{equation}
The state $\ket{\psi_3}$ in eq.(\ref{3Qent2}) can be created using this circuit:
\begin{center}
\begin{quantikz}
\lstick{\ket{0}}& \qw            & \gate{\hat{H}}  &\ctrl{2}  & &\ctrl{1} & \qw    \\
\lstick{\ket{0}}& \qw            & \gate{\hat{H}}  &  &\ctrl{1} &\gate{\hat{Z}} & \qw        \\
\lstick{\ket{0}}& \qw            &\gate{\hat{H}}  &\gate{\hat{Z}} &\gate{\hat{Z}} & &  \qw   \\
\end{quantikz}
\end{center}

In other words, we have an example of entangled 3-qubit states whose score is again binomial!
\\

To conclude, we have studied the probability distribution of outcomes for quantum states made of identical qubits, both separable and entangled, that are invariant under the SWAP operator and with eigenvalue $+1$. This results in the symmetry that is necessary to make it a fair comparison with the classical case in that it does not matter which qubit is measured before the other (just like it does not matter which coin is tossed before the other). Not surprisingly, the distribution is binomial in the separable case, just like it is in the analogous classical case of $n$ coins. However, the puzzling observation is that for certain entangled states, maximally in some cases, the distribution is also binomial, as we showed for some two- and three-qubit states (This is not always the case. For example, the probability distribution for the four Bell states individually is not binomial \cite{bellNote}). Which begs the question: How can something so purely quantum behave in such a classical way? How disjointed is a quantum property such as entanglement from classical reality? Where do we draw the line between the two worlds?

We can turn to the example of Bertlmann's socks \cite{Bell} for some intuition. If we have a situation with classical correlations (his socks), it does not matter what basis we are in, the state of the system is never going to be found entangled in any basis. On the other hand, an entangled state can look entangled in one basis, but not the other. Similar observations can be made about the exhibition of a binomial distribution of outcomes. A separable state will display a binomially distributed outcome upon measurement in any basis that the state is measured, but an entangled state can look binomially distributed in one basis, but not the other. Measurements in some bases can make the entanglement \emph{hide} in the sense that the measurement results will be distributed in the same way as in the analogous classical case, but in another basis, entanglement would not be able to hide, as the measurement results will deviate from the binomial distribution. Similar observations can be seen in optics. For example, in \cite{A2007no1} an \emph{ad hoc} definition for the degree of polarization is shown to hide the full truth about the polarization of the light beam, in general, and can only provide accurate measures for the degree of polarization if the coherency matrix \cite{Wolf} that describes the light beam is real.

I would like to thank Professor Daniel F. V. James for helpful comments. This work was funded in part by EPSRC (Project Reference: EP/Y005260/1).


\begin{thebibliography}{}
\bibitem{SWAPnote} If $\text{SWAP}\ket{\psi}=\lambda\ket{\psi}$, since $\text{SWAP}.\text{SWAP}=\hat{I}$, where $\hat{I}$ is the identity operator, then $\lambda=\pm1$. If $\lambda=+1$ for two qubits, the eigenstate must be of the form $\ket{\psi}=\alpha\ket{00}+\beta(\ket{01}+\ket{10})+\delta\ket{11}$, where $|\alpha|^2+2|\beta|^2+|\delta|^2=1$. Conversely, if $\lambda=-1$, we are restricted to the singlet state $\ket{\Psi^-}=1/\sqrt{2}(\ket{01}-\ket{10})$, for which $P(0)=P(2)=0$ and $P(1)=1$, which is not a binomial distribution (for which $P(1)^2=4P(0)P(2)$), nor can it be transformed into a state that emulates a binomial distribution by applying two identical local unitaries, since $(\hat{U}\otimes\hat{U})\ket{\Psi^-}=\ket{\Psi^-}$ (up to a phase) \cite{ADBook}). One can transform $\ket{\Psi^-}$ into a different state by applying non-identical local unitaries, but then we break the symmetry under the $\text{SWAP}$ operation.
\end{thebibliography}
\end{document}